\documentclass[twocolumn,aps,prb,superscriptaddress,amsmath,amssymb,showpacs,floatfix,preprintnumbers]{revtex4-2}
\usepackage{float}
\usepackage{textcomp}
\usepackage{amsmath,amssymb,amscd,hyperref}
\usepackage{graphicx}
\makeatletter
\usepackage{url}
\usepackage{grffile}
\usepackage{bbold}
\usepackage{comment}
\usepackage{dirtytalk}
\usepackage{chngcntr}
\usepackage{tabularx}
\usepackage{multirow}
\usepackage{soul}
\usepackage{cleveref}
\usepackage{braket}
\usepackage{makecell}

\newcommand{\kpar}{\mathbf{k}_\parallel}
\newcommand{\area}{\mathcal{S}}

\usepackage{dcolumn}
\usepackage{color}
\DeclareGraphicsExtensions{.png .jpg .pdf}
\usepackage{hyperref}
\hypersetup{
     colorlinks = true,
     linkcolor = blue,
     anchorcolor = blue,
     citecolor = blue,
     filecolor = blue,
     urlcolor = blue
     }
\usepackage{braket}
\usepackage{physics}
\usepackage{array}
\usepackage{booktabs}
\usepackage{soul}

\makeatother

\begin{document}

\title{The Casimir force as a macroscopic manifestation of quantum entanglement}

\author{H. M. Dong}
\email{hmdong@cumt.edu.cn}
\affiliation{School of Materials and Physics, China University of Mining and Technology, Xuzhou 221116, China}

\date{\today}

\begin{abstract}
The Casimir interaction between neutral conducting plates is usually attributed to the boundary-induced change of the vacuum zero-point energy. We develop a complementary description in terms of the vacuum's entanglement structure. We first rederive, with an explicit ultraviolet cutoff, the Casimir energy of a massless scalar field with Dirichlet boundary conditions and of the electromagnetic field between perfect conductors, and identify which cutoff-dependent terms cancel or are independent of the separation $a$. We then show that the reduced state of any spatial subregion of the confined vacuum is exactly a Gibbs state of its modular (entanglement) Hamiltonian, that ideal plates decouple the cavity from the exterior, and that the plate-induced, cutoff-independent part of the entanglement entropy across a plane parallel to the plates scales as $\area/a^2$, where $\area$ is the plate area. Introducing the Casimir temperature $T_{\rm C}=\hbar c/(k_B a)$, which is twice the temperature $T^{*}=\hbar c/(2k_B a)$ that appears in the Euclidean crossed channel and controls thermal corrections, we define the Casimir entropy $S_{\rm C}=-E/T_{\rm C}=\pi^2 k_B\area/(720a^2)$ and propose that it measures the plate-induced vacuum entanglement. The Casimir force then obeys the exact identity $F=\tfrac{3}{2}T_{\rm C}\,\partial S_{\rm C}/\partial a=-\pi^2\hbar c\area/(240a^4)$, which is independent of the normalization of $T_{\rm C}$; two thirds of the force arise from the entropy gradient and one third from the $a$ dependence of $T_{\rm C}$. We compare $T_{\rm C}$ with the Unruh and Hawking temperatures and outline a lattice calculation that directly tests the proposed identification.
\end{abstract}

\maketitle

\section{Introduction}

Two neutral, parallel conducting plates in vacuum attract each other. This effect, predicted by Casimir in 1948~\cite{casimir1948}, has been measured with increasing precision using torsion pendulums, atomic force microscopes, and micromechanical oscillators~\cite{lamoreaux1997, mohideen1998, bressi2002, Klimchitskaya2009, Bordag2001}. In the textbook picture, the plates restrict the allowed electromagnetic modes, and the force follows from the separation dependence of the regularized zero-point energy. An equivalent picture, emphasized by Jaffe~\cite{jaffe2005}, regards the force as a retarded van der Waals interaction between the charges in the plates. In that picture the force depends on the coupling between field and matter and reduces to the universal perfect-conductor result only in the limit of ideal reflection. Lifshitz theory provides the general framework for real materials~\cite{lifshitz1956}.

Quantum information theory offers a third viewpoint. The vacuum of a relativistic quantum field is a strongly entangled state: the reduced state of any spatial region is mixed, and its von Neumann entropy obeys an area law~\cite{bombelli1986, Casini_2009}. For a half-space, the Bisognano--Wichmann theorem shows that the reduced vacuum state is exactly thermal with respect to the boost generator~\cite{bisognano1975}. This gives rise to the Unruh temperature~\cite{unruh1976, Crispino2008} and, through the near-horizon geometry, is closely related to Hawking radiation~\cite{hawking1975, bekenstein1973}. The entanglement of Hawking radiation has been studied in analog systems~\cite{Steinhauer2015}, entanglement in Unruh radiation has been investigated with quantum simulation~\cite{Hu2018psq}, and the entropy of Hawking radiation can be computed with the standard entanglement-entropy formula~\cite{alm2020}. These effects share a common structure: geometry or boundary conditions acting on vacuum fluctuations produce thermal behavior characterized by a temperature set by a geometric length~\cite{Aros2024zxd}.

Several works have connected Casimir physics to entanglement and information. The dynamical Casimir effect creates entangled photon pairs~\cite{Wilson2011, Macri2017ent}, and its thermodynamic entropy depends on the coherence and entanglement generated between field modes~\cite{deOliveira2023yej}. The Casimir energy has been expressed as a von Neumann entropy of a mixed pseudodensity matrix in an effective two-qubit description~\cite{flachi2025}, and entanglement between field modes in Casimir-type geometries has been analyzed in Refs.~\cite{Romualdo2019, Felicetti2014}. Ref.~\cite{temporary5670} presented a thermodynamic treatment of the Casimir effect, and Refs.~\cite{lam2005, kar1999, Jiang_2009} discussed related links between thermodynamics, horizons, and boundaries. Measurements now reach the percent level and probe both nontrivial geometries~\cite{Rodriguez2011okw} and the thermal Casimir force~\cite{sushkov2011}. However, how boundary geometry reorganizes vacuum entanglement, and how that reorganization relates to the force, remains unsettled.

In this paper we give a precise formulation of that relation for the parallel-plate geometry. Our results are the following. (i) We rederive the Casimir energy with an explicit exponential cutoff, for a Dirichlet scalar field and for the electromagnetic field, and identify the volume and surface terms that do not contribute to the force (Sec.~\ref{sec:energy}). (ii) We describe the entanglement structure of the confined vacuum: reduced states are exact Gibbs states of the modular Hamiltonian, ideal plates decouple the cavity from the exterior, and the plate-induced universal entanglement across a plane parallel to the plates scales as $\area/a^2$ (Sec.~\ref{sec:entanglement}). (iii) We introduce the Casimir temperature $T_{\rm C}$, relate it to the crossed-channel temperature that controls thermal corrections, define the Casimir entropy $S_{\rm C}$, and state the hypothesis that it measures plate-induced entanglement (Sec.~\ref{sec:temperature}). (iv) We derive an exact identity expressing the Casimir force through the gradient of $S_{\rm C}$ and compare it with entropic forces (Sec.~\ref{sec:force}). (v) We compare with the Unruh and Hawking effects and propose a direct numerical test (Sec.~\ref{sec:discussion} and Appendix~\ref{app:lattice}).

\section{Casimir energy of the confined vacuum}\label{sec:energy}

\begin{figure}[t]
\centering
\includegraphics[width=0.9\columnwidth]{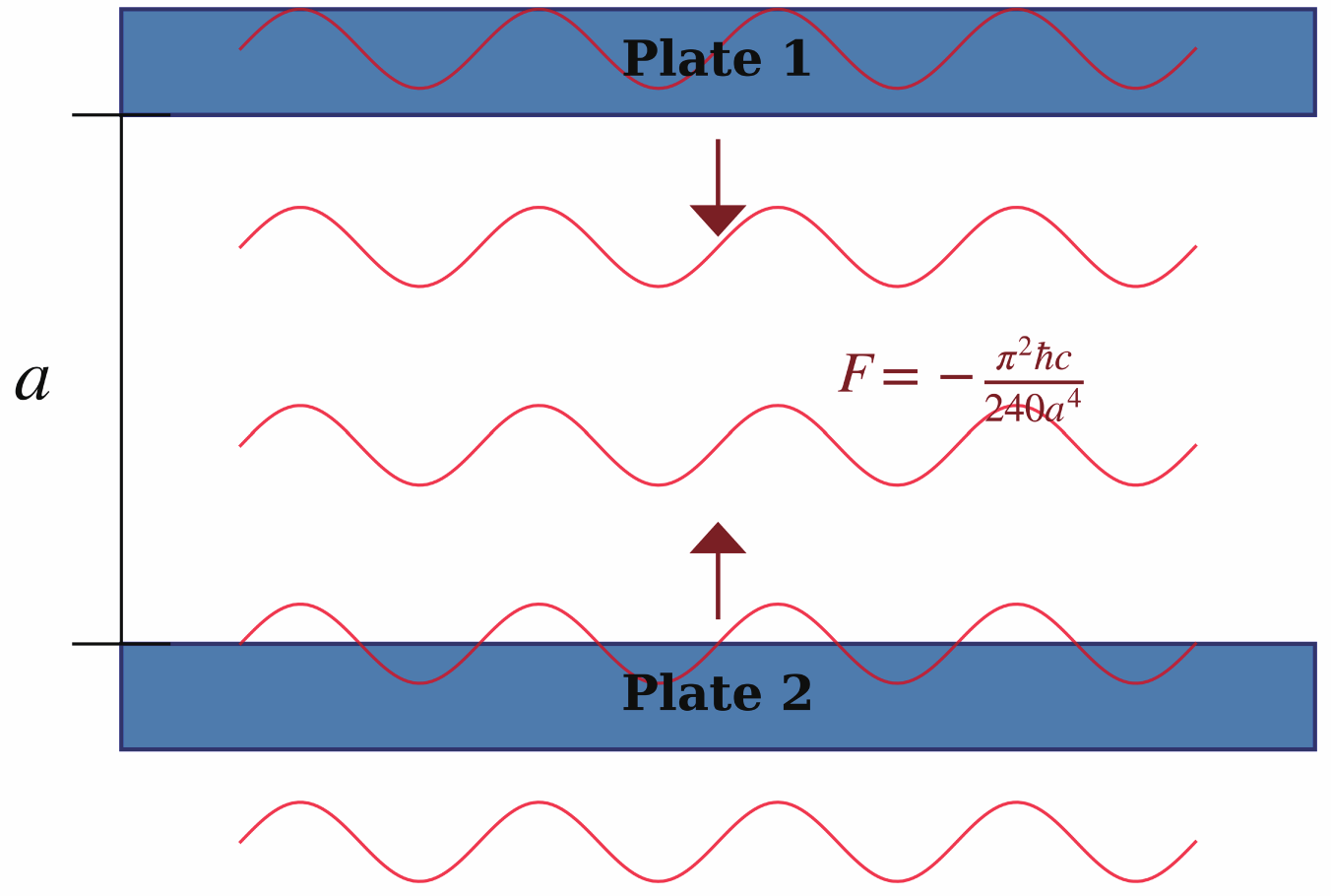}
\caption{Geometry. Two parallel, perfectly reflecting plates of area $\area$ are placed at $z=0$ and $z=a$. Between the plates, the normal wave number is quantized, $k_z=n\pi/a$, and the vacuum produces an attractive force $F$ between the plates.}
\label{fig1}
\end{figure}

We consider a real massless scalar field $\phi(t,\mathbf{r})$ with Lagrangian density
\begin{equation}
\mathcal{L}=\frac{1}{2c^2}\left(\partial_t\phi\right)^2-\frac{1}{2}\left(\nabla\phi\right)^2 ,
\end{equation}
confined between two plates at $z=0$ and $z=a$ with area $\area\gg a^2$ (Fig.~\ref{fig1}). Dirichlet boundary conditions, $\phi=0$ on both plates, quantize the normal wave number,
\begin{equation}
k_z=\frac{n\pi}{a},\qquad n=1,2,3,\cdots,
\end{equation}
while the transverse wave vector $\kpar=(k_x,k_y)$ remains continuous. The mode $n$ frequencies are
\begin{equation}
\omega_n(\kpar)=c\sqrt{k_\parallel^2+\left(\frac{n\pi}{a}\right)^2}.
\end{equation}
The canonically normalized field operator is
\begin{align}
\phi(t,\mathbf{r})=&\sum_{n=1}^{\infty}\int\frac{d^2k_\parallel}{(2\pi)^2}\sqrt{\frac{\hbar c^2}{\omega_n a}}\,\sin\!\left(\frac{n\pi z}{a}\right)\nonumber\\
&\times\left[a_n(\kpar)\,e^{i(\kpar\cdot\mathbf{x}_\parallel-\omega_n t)}+\text{H.c.}\right],
\label{eq:modes}
\end{align}
with the speed of light in a vacuum $c$, the reduced Planck constant $hbar$, and $[a_n(\kpar),a_m^\dagger(\kpar')]=(2\pi)^2\delta_{nm}\delta^{(2)}(\kpar-\kpar')$. The factor $\sqrt{2/a}$ normalizes $\sin(n\pi z/a)$ on $[0,a]$, and the factor $c^2$ follows from the canonical momentum $\pi=\partial_t\phi/c^2$. The Hamiltonian is
\begin{equation}
H=\sum_{n=1}^{\infty}\int\frac{d^2k_\parallel}{(2\pi)^2}\,\hbar\omega_n\,a_n^\dagger a_n+E_{\rm plate},
\end{equation}
Using the area $\area=(2\pi)^2\delta^{(2)}(0)$ based on the Fourier transform, the vacuum energy between the plates is
\begin{equation}
E_{\rm plate}=\frac{\hbar\area}{2}\sum_{n=1}^{\infty}\int\frac{d^2k_\parallel}{(2\pi)^2}\,\omega_n .
\label{eq:Eplate}
\end{equation}

The sum in Eq.~(\ref{eq:Eplate}) diverges. Physically, real plates become transparent above their plasma frequency, so we insert the cutoff factor $e^{-\omega_n/\Lambda}$ and define the cutoff length $\lambda\equiv c/\Lambda$ by high-frequency (Ultraviolet) regularization. In polar coordinates, we have
\begin{equation}
E_{\rm plate}(\Lambda)=\frac{\hbar c\,\area}{4\pi}\sum_{n=1}^{\infty}\int_0^\infty k\,dk\,\sqrt{k^2+\kappa_n^2}\;e^{-\lambda\sqrt{k^2+\kappa_n^2}},
\end{equation}
with $\kappa_n=n\pi/a$. By substitution $u=\sqrt{k^2+\kappa_n^2}$, $u\,du=k\,dk$, it gives
\begin{equation}
\int_{\kappa_n}^{\infty}u^2e^{-\lambda u}\,du=\frac{\partial^2}{\partial\lambda^2}\left(\frac{e^{-\lambda\kappa_n}}{\lambda}\right).
\end{equation}
Here $\lambda$ is an effective short-distance cutoff length set by the high-frequency material response. The sum over $n$ is now a geometric series. Considering $\sum_{n\geq1}e^{-n\pi\lambda/a}=(e^{\pi\lambda/a}-1)^{-1}$, then we can have
\begin{equation}
E_{\rm plate}(\Lambda)=\frac{\hbar c\,\area}{4\pi}\,\frac{\partial^2}{\partial\lambda^2}\left[\frac{1}{\lambda}\,\frac{1}{e^{\pi\lambda/a}-1}\right].
\end{equation}
Using the Bernoulli expansion $(e^x-1)^{-1}=x^{-1}-\tfrac12+\tfrac{x}{12}-\tfrac{x^3}{720}+O(x^5)$ and differentiating twice, we obtain
\begin{equation}
\frac{E_{\rm plate}(\Lambda)}{\area}=\frac{3\hbar c\,a}{2\pi^2\lambda^4}-\frac{\hbar c}{4\pi\lambda^3}-\frac{\pi^2\hbar c}{1440\,a^3}+O\!\left(\frac{\lambda^2}{a^5}\right).
\label{eq:expansion}
\end{equation}

The three terms in Eq. \eqref{eq:expansion} have distinct physical meanings. The first is proportional to the volume $\area a$ and equals the free-space vacuum energy in the same volume,
\begin{equation}
E_{\rm free}(\Lambda)=\frac{\hbar\area a}{2}\int\frac{d^3k}{(2\pi)^3}\,\omega_{\mathbf{k}}\,e^{-\omega_{\mathbf{k}}/\Lambda}=\frac{3\hbar c\,\area a}{2\pi^2\lambda^4},
\label{eq:Efree}
\end{equation}
with $\omega_{\mathbf{k}}=c|\mathbf{k}|$. The second term is a surface energy of the two plates, which is independent of $a$ and therefore exerts no force. The third term is finite, independent of the cutoff, and depends on the separation. The Casimir energy is defined by removing the volume and surface terms,
\begin{equation}
\begin{aligned}
E_{\rm D}(a) &=\lim_{\Lambda\to\infty}\left[E_{\rm plate}(\Lambda)-E_{\rm free}(\Lambda)-E_{\rm surf}(\Lambda)\right]\\& =-\frac{\pi^2\hbar c\,\area}{1440\,a^3},
\end{aligned}
\label{eq:ED}
\end{equation}
where $E_{\rm surf}=-\hbar c\area/(4\pi\lambda^3)$. Here, subtracting $E_{\rm free}$ removes the bulk contribution: in a fixed box of length L, the exterior regions have total width $L-a$, so their volume energy combines with the interior term proportional to a into an a-independent total. After removal of the similarly a-independent surface term, the remaining interaction energy is Eq.~(\ref{eq:ED}). Zeta-function regularization gives the same finite result (see Appendix~\ref{app:regularization}), consistent with the regulator independence of the separation-dependent term~\cite{Bordag2001, ELIZALDE2000125}.

Between perfectly conducting plates, the electromagnetic field separates into transverse-electric (TE) and transverse-magnetic (TM) modes. For each $\kpar\neq0$, the TE modes behave like a scalar field with Dirichlet conditions ($n\geq1$), and the TM modes like a scalar field with Neumann conditions ($n\geq0$). As shown in Appendix~\ref{app:regularization}, the Neumann field has the same finite term as the Dirichlet field and a surface term of opposite sign, so the surface terms cancel in the sum. The electromagnetic Casimir energy is therefore twice the scalar result, which is
\begin{equation}
E(a)=-\frac{\pi^2\hbar c\,\area}{720\,a^3}.
\label{eq:EEM}
\end{equation}
In this work, $E(a)$ denotes this electromagnetic result. 

\section{Entanglement structure of the confined vacuum}\label{sec:entanglement}

To define the reduced state of a spatial region, we regularize the field on a lattice with spacing $\varepsilon$. After the standard canonical rescaling of the discretized field and momentum, a free field takes the oscillator form $H=\tfrac12\sum_i\pi_i^2+\tfrac12\sum_{ij}\phi_iK_{ij}\phi_j$, where we use $\hbar=1$ and absorb the overall factors associated with $c$, the lattice measure, and the field normalization into $\pi_i$ and $K$. We retain the dependence on the physical lattice spacing $\varepsilon$ in $K$. The vacuum is a pure Gaussian state with correlators $X_{ij}=\langle\phi_i\phi_j\rangle=\tfrac12(K^{-1/2})_{ij}$ and $P_{ij}=\langle\pi_i\pi_j\rangle=\tfrac12(K^{1/2})_{ij}$~\cite{bombelli1986, Casini_2009}. For a space region $\mathcal{A}$ with complement $\mathcal{B}$, the reduced state $\rho_\mathcal{A}={\rm Tr}_\mathcal{B}|0\rangle\langle0|$ is Gaussian and is fixed by the restricted correlators $X_\mathcal{A}$ and $P_\mathcal{A}$. Its symplectic eigenvalues $\nu_j\geq\tfrac12$ are the eigenvalues of $\sqrt{X_\mathcal{A}P_\mathcal{A}}$.

Every such state can be written exactly as a Gibbs state of a quadratic modular Hamiltonian,
\begin{equation}
\rho_\mathcal{A}=\frac{1}{Z}\exp\!\Big(-\sum_j\epsilon_j\,b_j^\dagger b_j\Big),\qquad \epsilon_j=\ln\frac{\nu_j+\tfrac12}{\nu_j-\tfrac12},
\label{eq:modular}
\end{equation}
where the $b_j$ are bosonic modes localized in $\mathcal{A}$. The mean occupations of these modes have the Bose--Einstein form
\begin{equation}
\sigma_j=\langle b_j^\dagger b_j\rangle=\frac{1}{e^{\epsilon_j}-1}=\nu_j-\frac12 .
\label{eq:occupation}
\end{equation}
The dimensionless numbers $\epsilon_j$ form the entanglement spectrum. Equation~(\ref{eq:occupation}) has a thermal form, and the vacuum is at zero temperature, and the mixedness of $\rho_\mathcal{A}$ comes entirely from entanglement with $\mathcal{B}$. The entanglement entropy is
\begin{equation}
S_{\rm ent}=k_B\sum_j\left[(1+\sigma_j)\ln(1+\sigma_j)-\sigma_j\ln\sigma_j\right].
\label{eq:Sent}
\end{equation}

By the modewise decomposition of pure Gaussian states, local symplectic transformations in $\mathcal{A}$ and $\mathcal{B}$ bring the vacuum into a product of two-mode squeezed states between partner modes,
\begin{equation}
|0\rangle=\bigotimes_j\sum_{m=0}^{\infty}\frac{\tanh^m r_j}{\cosh r_j}\,|m\rangle_{\mathcal{A},j}\otimes|m\rangle_{\mathcal{B},j},
\label{eq:TMSV}
\end{equation}
with $\sinh^2r_j=\sigma_j$ and $\tanh^2r_j=e^{-\epsilon_j}$. The direct product includes all paired entangled modes by default; unpaired modes correspond to $r_j=0$ or the local vacuum. The partner modes are not the cavity eigenmodes of Eq.~(\ref{eq:modes}). They are determined by the region $\mathcal{A}$ and are concentrated near its boundary, which is why the entropy is dominated by an area-law term.

For a half-space, the modular Hamiltonian has a known closed form. The Bisognano--Wichmann theorem gives $\rho_\mathcal{A}\propto\exp(-2\pi K_{\rm boost}/\hbar)$, where $K_{\rm boost}=\int_{z>0}d^3x\,z\,T_{00}/c$ generates boosts~\cite{bisognano1975}. An observer held at a fixed distance $z$ from the entangling plane has proper acceleration $a_u=c^2/z$ and sees a local temperature $\hbar a_u/(2\pi k_Bc)$, the Unruh temperature~\cite{unruh1976, Crispino2008}. In this case the thermal character of the vacuum, as seen from a subregion, follows exactly from entanglement.

The choice of bipartition matters. Take first $\mathcal{A}$ as the cavity interior and $\mathcal{B}$ as the exterior. For ideal Dirichlet plates, the field vanishes on the plates, the Hamiltonian splits as $H=H_{\rm in}+H_{\rm out}$, and the vacuum factorizes as $|0\rangle=|0_{\rm in}\rangle\otimes|0_{\rm out}\rangle$. The interior and exterior are then not entangled at all. Entanglement across the plates appears only for imperfect, partially transparent plates. In that case, it depends on the material response, consistent with the observation that the Casimir force depends on how strongly the field couples to matter~\cite{jaffe2005,lifshitz1956}.

The universal, material-independent dependence on $a$ therefore comes from bipartitions inside the cavity. We take the entangling surface $\Sigma$ to be the plane $z=z_0$, $0<z_0<a$, parallel to the plates, with $\mathcal{A}=\{0<z<z_0\}$ and $\mathcal{B}=\{z_0<z<a\}$. Ultraviolet divergences of the entanglement entropy are local to $\Sigma$, and the geometry near $\Sigma$ is flat and far from the plates on the cutoff scale. The only macroscopic length is $a$. Therefore
\begin{equation}
S_\mathcal{A}=k_B\left[\gamma\,\frac{\area}{\varepsilon^2}+\kappa\!\left(\frac{z_0}{a}\right)\frac{\area}{a^2}\right]+O(\varepsilon),
\label{eq:Sstructure}
\end{equation}
where $\gamma$ depends on the regularization and $\kappa$ is a universal function. A flat entangling surface that does not intersect the boundaries produces no logarithmic term in $3+1$ dimensions. The area-law term is independent of $a$. The plate-induced part,
\begin{equation}
\begin{aligned}
\Delta S_\mathcal{A}(a)&=S_\mathcal{A}(a)-S_\mathcal{A}(a\to\infty)\big|_{z_0/a\ {\rm fixed}}\\&=k_B\,\kappa\!\left(\frac{z_0}{a}\right)\frac{\area}{a^2},
\end{aligned}
\label{eq:DeltaS}
\end{equation}
is finite and independent of the cutoff. Equations~(\ref{eq:Sstructure}) and (\ref{eq:DeltaS}) play the role for entanglement that Eq.~(\ref{eq:expansion}) plays for energy: a cutoff-dependent term that does not depend on $a$, plus a universal term fixed by the geometry.

Since a is the only macroscopic scale in the conformal cavity problem, the finite plate-induced terms scale as $\hbar c\area/a^3$ for the energy and $k_B\area/a^2$ for the entropy, defining the temperature scale $\hbar c/(k_Ba)$. Dimensional analysis fixes these powers but not their coefficients or the microscopic interpretation of the entropy.

\section{Casimir temperature and Casimir entropy}\label{sec:temperature}

\begin{figure}[t]
\centering
\includegraphics[width=0.9\columnwidth]{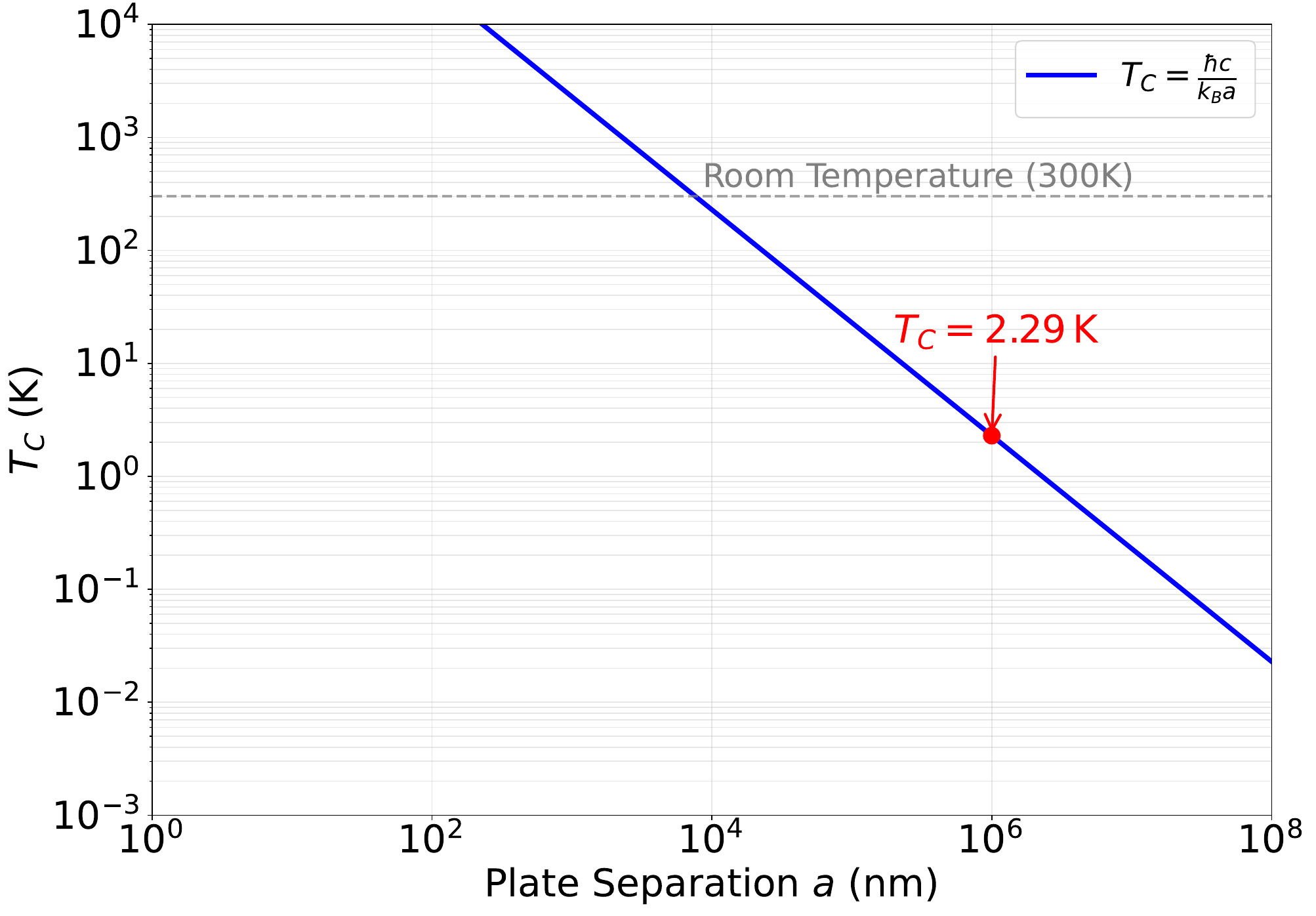}
\caption{Casimir temperature $T_{\rm C}=\hbar c/(k_Ba)$ versus plate separation $a$. The marked point is $T_{\rm C}\simeq2.29$\,K at $a=1$\,mm. The horizontal line marks room temperature, $300$\,K, which $T_{\rm C}$ reaches at $a\simeq7.6\,\mu$m. Thermal corrections to the Casimir interaction become important when the physical temperature exceeds $T^{*}=T_{\rm C}/2$ [Eqs.~(\ref{eq:lowT}) and (\ref{eq:highT})].}
\label{fig2}
\end{figure}

In this work, we define the Casimir effective temperature
\begin{equation}
T_{\rm C}=\frac{\hbar c}{k_Ba},
\label{eq:TC}
\end{equation}
which is the temperature associated with the characteristic energy $\hbar c/a$ of the confined field. Numerically, $\hbar c/k_B=2.290\times10^{-3}$\,K\,m, so $T_{\rm C}\simeq2.29$\,K for $a=1$\,mm, $T_{\rm C}\simeq2.29\times10^{3}$\,K for $a=1\,\mu$m, and $T_{\rm C}=300$\,K for $a\simeq7.6\,\mu$m (Fig.~\ref{fig2}). We find that $T_{\rm C}$ is inversely proportional to a geometric length, as are the Unruh and Hawking temperatures. It is not the temperature of a heat bath. It sets the scale of the entanglement spectrum of the modes affected by the plates. It shows that smaller separations produce stronger plate-induced correlations.

We note that the scale $T_{\rm C}$ has a precise counterpart in the Euclidean formulation. By the method of images, the field between perfect conductors separated by $a$ is related to a field periodic in $z$ with period $2a$: the Dirichlet (TE) and Neumann (TM) modes together make up all the periodic modes. In Euclidean signature, the compact $z$ direction can be read as imaginary time. In this crossed channel, the confined vacuum becomes a thermal photon gas at temperature, which is
\begin{equation}
T^{*}=\frac{\hbar c}{2k_Ba}=\frac{T_{\rm C}}{2}.
\end{equation}
The correspondence is exact for the energy density. The Casimir energy density between the plates, $u=E/(\area a)=-\pi^2\hbar c/(720a^4)$, equals the free energy density of blackbody radiation at $T^{*}$,
\begin{equation}
f(T^{*})=-\frac{\pi^2(k_BT^{*})^4}{45(\hbar c)^3}=-\frac{\pi^2\hbar c}{720\,a^4},
\end{equation}
a result that underlies the temperature-inversion symmetry found by Brown and Maclay~\cite{brown1969}.

The same scale controls the physical thermal Casimir effect. For ideal plates at temperature $T\ll T^{*}$, the free energy per unit area is written as~\cite{brown1969,Bordag2001}
\begin{equation}
\frac{\mathcal{F}(a,T)}{\area}=-\frac{\pi^2\hbar c}{720a^3}\left[1+\frac{45\zeta(3)}{\pi^3}\left(\frac{T}{T^{*}}\right)^3-\left(\frac{T}{T^{*}}\right)^4\right]+\dots,
\label{eq:lowT}
\end{equation}
while for $T\gg T^{*}$ it approaches the classical limit, which reads
\begin{equation}
\frac{\mathcal{F}(a,T)}{\area}\simeq-\frac{\zeta(3)k_BT}{8\pi a^2}.
\label{eq:highT}
\end{equation}
The vacuum (entanglement-dominated) contribution therefore dominates for $T\ll T^{*}$, i.e., for $a\ll\hbar c/(2k_BT)\simeq3.8\,\mu$m at room temperature. This is the regime in which most precision experiments operate, and the crossover to the thermal regime has been observed~\cite{sushkov2011}. The normalization of the Casimir temperature is a convention: $T_{\rm C}$ and $T^{*}$ differ by a factor of two. As shown in Sec.~\ref{sec:force} below, the force identity does not depend on this choice.

We define the Casimir entropy through the Gibbs-type relation
\begin{equation}
E(a)=-T_{\rm C}\,S_{\rm C}(a),
\label{eq:Gibbs}
\end{equation}
which, with Eqs.~(\ref{eq:EEM}) and (\ref{eq:TC}), gives
\begin{equation}
S_{\rm C}(a)=\frac{\pi^2k_B\area}{720\,a^2}.
\label{eq:SC}
\end{equation}
$S_{\rm C}$ is positive, finite, independent of the cutoff, proportional to the plate area, and decreases as $a^{-2}$. These properties match those of the plate-induced entanglement entropy in Eq.~(\ref{eq:DeltaS}). These properties match those of the plate-induced entanglement entropy in Eq.~(\ref{eq:DeltaS}). This leads us to the identification \textit{Hypothesis} (\textit{H}). $S_{\rm C}$ measures the plate-induced, universal part of the vacuum entanglement. Equivalently, for the modes affected by the plates, the modular Hamiltonian is governed by the single energy scale $k_BT_{\rm C}$.

Equation~(\ref{eq:modular}) shows that the reduced vacuum state of any region is exactly a Gibbs state of its modular Hamiltonian. For a half-space, the Bisognano--Wichmann theorem relates the modular Hamiltonian to the boost generator and fixes the corresponding geometric temperature; the same structure holds for spherical regions in conformal field theory. In the crossed channel, the confined vacuum has the energy density of a thermal state at $T^{*}\propto T_{\rm C}$. These exact results provide support for (\textit{H}), but do not establish it. We treat (\textit{H}) as a conjecture. The entanglement first law,
\begin{equation}
\delta S_\mathcal{A}=k_B\,\delta\langle K_\mathcal{A}\rangle,
\end{equation}
applies to small perturbations of the state at fixed modular Hamiltonian $K_\mathcal{A}$~\cite{Casini_2009}. If $K_\mathcal{A}\simeq H_\mathcal{A}/(k_BT_{\rm C})$, it gives $\delta S_\mathcal{A}=\delta E_\mathcal{A}/T_{\rm C}$ at fixed $a$. This relation governs changes of the state, not the dependence of the entropy on the plate separation. That dependence is contained in Eq.~(\ref{eq:Gibbs}) and can be tested by the lattice calculation described in Appendix~\ref{app:lattice}. Equation~(\ref{eq:Gibbs}) should not be interpreted as a heat-exchange relation: the vacuum exchanges no heat with the plates. Under an adiabatic displacement of the plates, the change in Casimir energy is the work performed by the vacuum $dE=-F\,da$.

Table~\ref{tab1} compares the three effects. In each case, the temperature has the form $\hbar c/(k_B\ell)$ times a pure number, where $\ell$ is a geometric length: the plate separation $a$, the acceleration length $\ell_{\rm U}=c^2/a_u$, or the Schwarzschild radius $r_s=2GM/c^2$. This gives $T_{\rm U}=\hbar a_u/(2\pi k_Bc)$ and $T_{\rm H}=\hbar c^3/(8\pi Gk_BM)$~\cite{unruh1976,hawking1975,Crispino2008,Munoz2018}. In each case the associated entropy is proportional to an area: the plate area, the area of the Rindler horizon, or the area of the event horizon~\cite{bombelli1986, bekenstein1973}.

There are also differences. The Unruh and Hawking temperatures follow exactly from the modular structure of the vacuum or from the near-horizon geometry, and their normalization is fixed. $T_{\rm C}$ is a scale fixed by dimensional analysis and by the crossed channel, and its normalization is conventional. The Rindler entanglement entropy diverges and is dominated by the cutoff, while $S_{\rm C}$ is finite and universal. The Bekenstein--Hawking entropy is finite because gravity supplies the length $\ell_P=\sqrt{G\hbar/c^3}$.

\begin{table}[t]
\caption{Temperatures and entropies associated with vacuum fluctuations in three geometries. $\area$ is the plate area, $A$ the horizon area, $\varepsilon$ a short-distance cutoff, $\gamma$ a regularization-dependent constant, and $\ell_P^2=G\hbar/c^3$.}
\label{tab1}
\begin{ruledtabular}
\begin{tabular}{llll}
Effect & Length $\ell$ & Temperature & Entropy \\
\hline
Casimir & $a$ & $T_{\rm C}=\dfrac{\hbar c}{k_B a}$ & $S_{\rm C}=\dfrac{\pi^2k_B\area}{720a^2}$ \\[8pt]
Unruh & $c^2/a_u$ & $T_{\rm U}=\dfrac{\hbar c}{2\pi k_B\ell}$ & $S\simeq\gamma k_B\dfrac{A}{\varepsilon^2}$ \\[8pt]
Hawking & $2GM/c^2$ & $T_{\rm H}=\dfrac{\hbar c}{4\pi k_B\ell}$ & $S_{\rm BH}=\dfrac{k_BA}{4\ell_P^2}$ \\
\end{tabular}
\end{ruledtabular}
\end{table}

\section{Casimir force from the entropy gradient}\label{sec:force}

The force on a plate is minus the derivative of the energy with respect to the separation, which reads
\begin{equation}
F=-\frac{\partial E}{\partial a}=-\frac{\pi^2\hbar c\,\area}{240\,a^4},
\label{eq:F}
\end{equation}
and the corresponding pressure is
\begin{equation}
P=\frac{F}{\area}=-\frac{\pi^2\hbar c}{240\,a^4}.
\label{eq:P}
\end{equation}
The negative sign means attraction. Numerically, $|P|\simeq1.3\times10^{-3}$\,Pa at $a=1\,\mu$m and $|P|\simeq13$\,Pa at $a=100$\,nm.

The cutoff-dependent terms do not contribute. In the energy, the surface term in Eq.~(\ref{eq:expansion}) is independent of $a$ and cancels between TE and TM modes. The volume term is compensated by the exterior regions, as explained after Eq.~(\ref{eq:ED}). In the entropy, the area-law term of Eq.~(\ref{eq:Sstructure}) is independent of $a$. These terms represent the self-energy and self-entanglement of each boundary, not an interaction between the plates.

Inserting Eq.~(\ref{eq:Gibbs}) into Eq.~(\ref{eq:F}) gives
\begin{equation}
F=S_{\rm C}\frac{\partial T_{\rm C}}{\partial a}+T_{\rm C}\frac{\partial S_{\rm C}}{\partial a}.
\end{equation}
With $T_{\rm C}\propto a^{-1}$ and $S_{\rm C}\propto a^{-2}$, the two terms are $-\pi^2\hbar c\area/(720a^4)$ and $-\pi^2\hbar c\area/(360a^4)$. Their sum reproduces Eq.~(\ref{eq:F}). Since $S_{\rm C}\,\partial_aT_{\rm C}=\tfrac12T_{\rm C}\,\partial_aS_{\rm C}$, the force can be written as
\begin{equation}
F=\frac{3}{2}\,T_{\rm C}\,\frac{\partial S_{\rm C}}{\partial a}.
\label{eq:identity}
\end{equation}
Equation~(\ref{eq:identity}) has three properties. First, it is independent of the normalization of the temperature: under $T_{\rm C}\to\lambda T_{\rm C}$, Eq.~(\ref{eq:Gibbs}) requires $S_{\rm C}\to S_{\rm C}/\lambda$, and the product $T_{\rm C}\,\partial_aS_{\rm C}$ is unchanged. The same identity therefore holds with $T^{*}$ and $S^{*}=2S_{\rm C}$. Second, $F$ has the same sign as $\partial S_{\rm C}/\partial a$. Since $S_{\rm C}$ increases as $a$ decreases, the plates are pulled toward configurations with larger Casimir entropy, as in an entropic force. Third, compared with the entropic-force form $F=T\,\partial S/\partial x$~\cite{verlinde2011}, Eq.~(\ref{eq:identity}) carries an extra factor of $3/2$: two thirds of the force comes from the entropy gradient at fixed temperature, and one third from the dependence of $T_{\rm C}$ on $a$. This difference arises because the effective temperature is set by the same length that is being varied.

\begin{figure}[t]
\centering
\includegraphics[width=0.9\columnwidth]{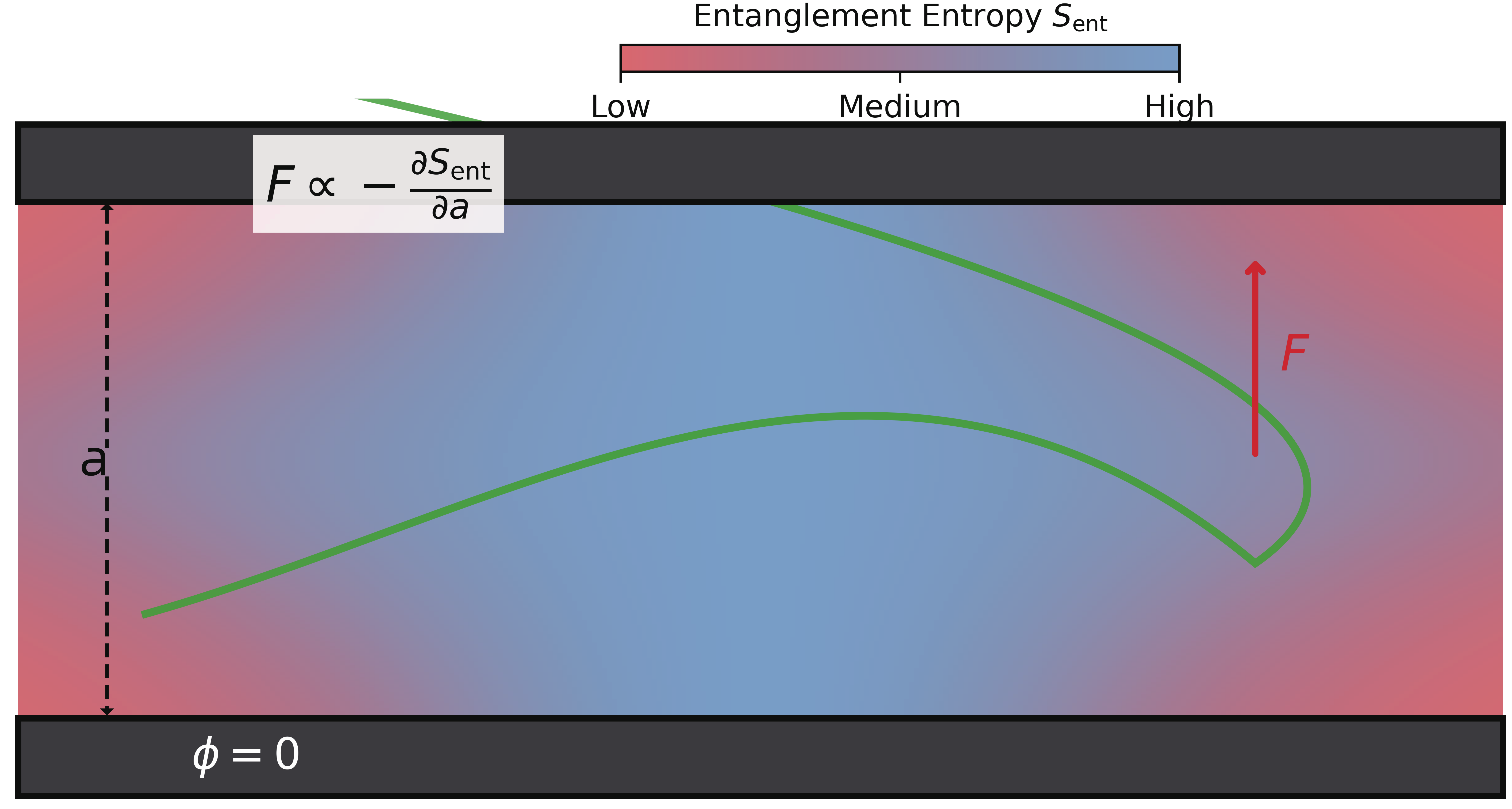}
\caption{Schematic of the Casimir force as a manifestation of vacuum entanglement. Plates separated by $a$ reshape the entanglement of the confined vacuum. The plate-induced entropy $S_{\rm C}\propto\area/a^2$ grows as $a$ decreases, and the attractive force obeys $F=\tfrac32T_{\rm C}\,\partial S_{\rm C}/\partial a$.}\label{fig3}
\end{figure}

Under hypothesis (\textit{H}), Eq.~(\ref{eq:identity}) states that the Casimir force measures how the plate-induced vacuum entanglement responds to a change of geometry. Independently of (\textit{H}), the identity is an exact rewriting of the Casimir force in terms of the thermodynamic quantities $T_{\rm C}$ and $S_{\rm C}$. Figure~\ref{fig3} summarizes this picture.

\section{Discussion and testable consequences}\label{sec:discussion}

The universal function $\kappa(z_0/a)$ in Eq.~(\ref{eq:DeltaS}) can be computed from first principles. Translation invariance parallel to the plates reduces the three-dimensional problem to a family of one-dimensional massive chains, one for each transverse momentum (Appendix~\ref{app:lattice}). Hypothesis (H) predicts that a plate-induced entanglement measure reproduces both the coefficient $\pi^2/720$ for the electromagnetic field ($\pi^2/1440$ per scalar degree of freedom) and the sign of Eq.~(\ref{eq:SC}). Natural candidates are $\Delta S_\mathcal{A}$ at a fixed relative position $z_0/a$, its average over $z_0$, or the mutual information between field layers adjacent to the two plates, which is positive, free of ultraviolet divergences, and decreases with $a$. 

Equations~(\ref{eq:lowT}) and (\ref{eq:highT}) show that the scale $T^{*}=T_{\rm C}/2$ separates the vacuum-dominated regime from the classical thermal regime. Measurements of the thermal Casimir force at micrometer separations~\cite{sushkov2011} therefore probe the scale at which, in the present picture, thermal fluctuations begin to compete with plate-induced vacuum entanglement. The results above hold for ideal reflectors. For metals, the perfect-conductor limit requires $a\gg\lambda_p=2\pi c/\omega_p$, which is about $140$\,nm for gold ($\hbar\omega_p\simeq9$\,eV). At smaller separations the force follows from Lifshitz theory~\cite{lifshitz1956, Klimchitskaya2009}. In the entanglement language, partially transparent plates couple the interior and exterior fields and also entangle the field with the material degrees of freedom. The universal results then become material dependent, consistent with Ref.~\cite{jaffe2005}.

Superconducting circuits have realized the dynamical Casimir effect~\cite{Wilson2011} and have been proposed for studying Casimir-type entanglement~\cite{Felicetti2014}. Quantum simulators of Unruh radiation~\cite{Hu2018psq} and analog black holes~\cite{Steinhauer2015} measure entanglement between field modes. Similar platforms with tunable boundary conditions could measure how mode entanglement depends on an effective cavity length and test Eq.~(\ref{eq:identity}) through the entanglement spectrum's response to a change in geometry~\cite{dod2010}. Relations of the form $dE=T\,dS$ between energy and horizon entanglement underlie derivations of Einstein's equations from thermodynamics~\cite{jacobson1995} and from the entanglement first law in holography~\cite{faulkner2014, mal2013}. The Casimir geometry provides a flat-space setting with a material boundary instead of a horizon, where these relations can be checked without gravity~\cite{Zhang2024}.

\section{Conclusions}

We have formulated the parallel-plate Casimir effect in terms of the entanglement structure of the vacuum. With an explicit cutoff, the Casimir energy separates into a volume term, a surface term independent of $a$, and the universal term $-\pi^2\hbar c\area/(720a^3)$ for the electromagnetic field ($-\pi^2\hbar c\area/(1440a^3)$ for a Dirichlet scalar). The reduced vacuum state of any subregion is exactly a Gibbs state of its modular Hamiltonian. Ideal plates decouple the cavity from the exterior, and the universal plate-induced entanglement across planes inside the cavity scales as $\area/a^2$. The Casimir temperature $T_{\rm C}=\hbar c/(k_Ba)$ is twice the crossed-channel temperature $T^{*}$ that controls thermal corrections. The Casimir entropy $S_{\rm C}=-E/T_{\rm C}=\pi^2k_B\area/(720a^2)$ has the same scaling and area dependence as the plate-induced entanglement, and we propose that it measures it. The Casimir force obeys the exact identity $F=\tfrac32T_{\rm C}\,\partial S_{\rm C}/\partial a$, which is independent of the normalization of $T_{\rm C}$. The lattice calculation outlined in Appendix~\ref{app:lattice} can confirm or refute the identification of $S_{\rm C}$ with vacuum entanglement.

\begin{acknowledgments}
This work is supported by the Jiangsu Key Laboratory of Low-Dimensional Material Physics and Physical State Manipulation Open Projects Fund (No.~LDMP2602), the Science and Technology Program of Xuzhou (No.~KC25001), and the National Natural Science Foundation of China (Grant Nos.~12374079 and 11604380).
\end{acknowledgments}

\appendix
\section{Regularization details}
\label{app:regularization}

\textit{Neumann field and TM modes.} For Neumann conditions, $\partial_z\phi=0$ on the plates, the mode functions are $\cos(n\pi z/a)$ with $n=0,1,2,\dots$. The sum over $n$ becomes $\sum_{n\geq0}e^{-n\pi\lambda/a}=(1-e^{-\pi\lambda/a})^{-1}=(e^{\pi\lambda/a}-1)^{-1}+1$. The additional constant contributes $(\hbar c\area/4\pi)\,\partial_\lambda^2(1/\lambda)=\hbar c\area/(2\pi\lambda^3)$, so the Neumann surface term is $+\hbar c\area/(4\pi\lambda^3)$. The volume and finite terms match the Dirichlet case. For the electromagnetic field (TE $=$ Dirichlet, TM $=$ Neumann), the surface terms cancel, the volume term equals the free-space energy of two polarizations, and the finite part is $2E_{\rm D}$, which gives Eq.~(\ref{eq:EEM}).

\textit{Zeta-function regularization.} In dimensional regularization of the transverse integral,
\begin{equation}
\int\frac{d^Dk}{(2\pi)^D}\left(k^2+\kappa^2\right)^{1/2}=\frac{\Gamma\!\left(-\tfrac{1+D}{2}\right)}{(4\pi)^{D/2}\,\Gamma\!\left(-\tfrac12\right)}\,\kappa^{1+D},
\end{equation}
which equals $-\kappa^3/(6\pi)$ at $D=2$. Then
\begin{equation}
\frac{E_{\rm D}}{\area}=-\frac{\hbar c}{12\pi}\sum_{n=1}^{\infty}\left(\frac{n\pi}{a}\right)^3=-\frac{\pi^2\hbar c}{12a^3}\,\zeta(-3)=-\frac{\pi^2\hbar c}{1440\,a^3},
\end{equation}
using $\zeta(-3)=1/120$. This agrees with Eq.~(\ref{eq:ED}).

\textit{Higher-order terms.} The remainder in Eq.~(\ref{eq:expansion}) comes from the $x^5$ and higher terms of the Bernoulli expansion and scales as $\hbar c\lambda^2/a^5$. It vanishes for $\Lambda\to\infty$. For real plates, $\lambda$ is of the order of the plasma wavelength, and these terms describe the leading finite-conductivity corrections~\cite{Bordag2001}.

\section{Lattice computation of the plate-induced entanglement}\label{app:lattice}

Translation invariance in $x$ and $y$ allows an exact reduction to one dimension. With the field in transverse plane waves, the vacuum correlators of the slab become
\begin{equation}
X(\mathbf{r},\mathbf{r}')=\int\frac{d^2k_\parallel}{(2\pi)^2}\,e^{i\kpar\cdot(\mathbf{x}_\parallel-\mathbf{x}'_\parallel)}\,X_{k_\parallel}(z,z'),
\end{equation}
and similarly for $P$. Here $X_{k_\parallel}$ and $P_{k_\parallel}$ are the vacuum correlators of a $1+1$ dimensional field of mass $\hbar k_\parallel/c$ on the interval $[0,a]$ with the same boundary conditions. Because the bipartition at $z=z_0$ respects transverse translations, the entropy decomposes as
\begin{equation}
S_\mathcal{A}=\area\int\frac{d^2k_\parallel}{(2\pi)^2}\,s_{k_\parallel}(z_0,a),
\end{equation}
where $s_{k_\parallel}$ is the entanglement entropy, computed with Eq.~(\ref{eq:Sent}), of the first $N_\mathcal{A}=z_0/\varepsilon$ sites of a harmonic chain of $N=a/\varepsilon$ sites with coupling matrix
\begin{equation}
K_{ij}=\frac{2\delta_{ij}-\delta_{i,j+1}-\delta_{i,j-1}}{\varepsilon^2}+k_\parallel^2\,\delta_{ij}
\end{equation}
and Dirichlet (or Neumann) ends.

The plate-induced part is obtained by subtracting the same quantity without plates, $s^{(\infty)}_{k_\parallel}$, computed for the same entangling point on an unbounded chain:
\begin{equation}
\kappa\!\left(\frac{z_0}{a}\right)=\frac{a^2}{2\pi}\int_0^\infty k\,dk\left[s_{k}(z_0,a)-s^{(\infty)}_{k}\right].
\end{equation}
For large $k$ the chain is gapped, the boundary effects decay as $e^{-2kz_0}$ and $e^{-2k(a-z_0)}$, and the integral converges. The cutoff dependence therefore cancels in the difference. Summing the Dirichlet and Neumann results gives the electromagnetic value of $\kappa$, to be compared with the prediction $\pi^2/720\simeq0.0137$ of hypothesis (H). The same reduction applies to the mutual information between layers adjacent to the plates.

\bibliography{ref}

\end{document}